\documentclass[10pt,a4paper]{article}
\usepackage[T1]{fontenc}
\usepackage{lmodern}
\usepackage{amsmath,amssymb,graphicx,booktabs,tabularx,caption,xcolor,placeins}
\usepackage{tikz-cd}
\usepackage[ruled,vlined,linesnumbered]{algorithm2e}
\SetKwInput{KwIn}{Input}
\SetKwInput{KwOut}{Output}
\SetAlFnt{\normalfont\rmfamily\fontsize{9.2bp}{11.35bp}\selectfont}
\SetAlCapFnt{\normalfont\rmfamily\bfseries\fontsize{9.9bp}{11.6bp}\selectfont}
\SetAlCapNameFnt{\normalfont\rmfamily\bfseries}
\SetKwSty{textbf}
\SetAlgoNlRelativeSize{-2}
\SetNlSty{textnormal}{}{}
\SetInd{0.45em}{0.9em}
\DontPrintSemicolon
\usepackage[hmargin=18mm,vmargin=19mm]{geometry}
\usepackage[nosort,compress]{cite}
\usepackage{enumitem}
\usepackage{xurl}
\usepackage[hidelinks,hypertexnames=false,pdfversion=1.7]{hyperref}
\DeclareCaptionLabelFormat{nphys}{Fig.~#2}
\DeclareCaptionLabelSeparator{nbar}{\space\textbar\space}
\hypersetup{pdftitle={A categorical harness for simultaneous end-to-end compilation of variational quantum programs},pdfauthor={Ximo Wang, Xi Zhao, Rui Li, Shikun Zhang, Zheng Qin, Kai Kang, Jianbo Sun, Yichi Zhang}}

\begin{document}

\begin{center}
{\LARGE A categorical harness for simultaneous end-to-end\\compilation of variational quantum programs\par}
\vspace{8pt}
{\normalsize Ximo Wang$^{1,2}$, Xi Zhao$^{3,\dagger}$, Rui Li$^{4,\dagger}$, Shikun Zhang$^{5}$, Zheng Qin$^{6,7}$, Kai Kang$^{8}$, Jianbo Sun$^{9}$ and Yichi Zhang$^{1,2,*}$\par}
\vspace{4pt}
{\small
$^{1}$College of Physics and Electronic Engineering, Shanxi University, Taiyuan 030006, China.\par
$^{2}$Collaborative Innovation Center of Extreme Optics, Shanxi University, Taiyuan 030006, China.\par
$^{3}$Beijing Academy of Quantum Information Sciences, Beijing 100193, China.\par
$^{4}$School of Mathematical Sciences, Beijing Information Science \& Technology University, Beijing, China.\par
$^{5}$School of Future Technology, Henan University, Zhengzhou 450046, China.\par
$^{6}$Research Institute of Beihang University in Shenzhen, Shenzhen 518057, China.\par
$^{7}$Jiangxi Beidouyun Intelligent Technology Co., Ltd., Nanchang, China.\par
$^{8}$School of Computer Science and Engineering, Sun Yat-sen University, Guangzhou 510006, China.\par
$^{9}$School of Mathematics (Zhuhai), Sun Yat-sen University, Zhuhai 519082, China.\par
$^{\dagger}$Xi Zhao and Rui Li contributed equally as joint second authors.\par
$^{*}$Correspondence: \href{mailto:zhangyichi@sxu.edu.cn}{zhangyichi@sxu.edu.cn}.\par
}
\end{center}

\begin{abstract}

Realizing large-scale fault-tolerant quantum computing hinges on quantum compilers to map abstract algorithms onto native physical hardware, yet existing compilation pipelines suffer from prohibitive compilation overheads, intricate hardware operations and degraded output fidelity, severely limiting their scalability. Choices made during gate decomposition and placement determine the routes and schedules available downstream. We represent a compiled program as a composition of maps between typed quantum--classical interfaces. Our categorical harness optimizes the composition against the task requirements and the physical cost of the complete program. Given a task specification and a realizable hardware platform, the harness rewrites the diagram, verifies the observables specified by the task and uses physical cost bounds to certify optimal end-to-end strategies. Across eleven neutral-atom pipelines, encoded quantum-memory and Steane benchmarks, nine variational applications and superconducting hardware, the harness improves on the corresponding host workflows, reducing native operation counts, depth, physical qubit occupancy and execution time while improving fidelity, logical readout accuracy and task acceptance. In four paired blocks on Haituo, the gate-minimum strategy used one-seventh as many native gates per shot as LightCone and reduced mean absolute energy error by 75.1\%. Together, these results establish categorical diagram rewriting as a rigorous foundation for scalable, resource-efficient quantum compilation across near-term and fault-tolerant architectures.

\end{abstract}

Quantum computation promises to unlock physical simulations, combinatorial optimization and cryptographic primitives far beyond the reach of classical machines. Realizing this potential on physical hardware depends on quantum compilers, which translate high-level algorithms into native gate or pulse sequences through gate decomposition, qubit mapping, routing, scheduling and layout optimization \cite{r1,r2,r3,r4,r5,r6}. In a neutral-atom array, for example, assigning gates to a layer determines which atom pairs the transport stage must bring together. Recent experimental breakthroughs have rapidly expanded the scale and fidelity of programmable quantum hardware. In neutral-atom arrays, defect-free optical-tweezer assembly and coherent atomic transport have progressed from tens of interacting Rydberg atoms to reconfigurable logical processors supporting parallel entangling gates, mid-circuit erasure conversion and fault-tolerant architectures \cite{r9,r10,r11,r12,r13,r14,r15,r16,r17}. In parallel, superconducting quantum processors have advanced from early coherent Cooper-pair-box control to circuit quantum electrodynamics architectures demonstrating beyond-classical sampling and quantum error correction below the surface-code threshold \cite{r18,r19,r20,r21,r22,r23}, built upon foundational quantum error-correcting codes and modern decoding strategies \cite{r24,r25,r26,r27}.

Building on these experimental platforms, practical variational quantum algorithms have emerged as a leading paradigm for near-term and early fault-tolerant quantum advantage \cite{r28,r29,r30,r31,r32,r33,r34}. By embedding parameterized quantum circuits within a classical optimization loop, variational quantum eigensolvers estimate molecular ground-state energies and material properties across prescribed observables \cite{r28,r30,r31}, while quantum approximate optimization algorithms sample bit strings to solve combinatorial and graph-theoretic problems \cite{r29,r32,r33}. Across these applications, circuit and pulse programs run within a classical loop \cite{r35,r36}. Early measurements can steer parameter updates and retries \cite{r34}. The physical cost depends on how the compiled operations compose over the complete job.

Routing-aware placement already exploits the dependence of routing on layout \cite{r40}. Extending this principle across the compiler requires a way to express what each stage passes to the next. We represent a stage as a map between typed quantum--classical interfaces \cite{r7,r8}. Composition connects the output of one stage to the input of the next and places independent branches side by side. The categorical harness rewrites these compositions, verifies the task observables and selects the native realization by its complete-job cost on the specified hardware (Fig. 1). We compare the program produced by each host workflow with the program produced after applying the harness on the same task and hardware. Across eleven neutral-atom compiler pipelines \cite{r37,r38,r39,r40,r41,r42,r43,r44,r45,r46,r47}, the harness improves at least three of the six reported metrics in each of the 44 comparisons in Fig. 2. The published circuit benchmarks deliver simultaneous resource and fidelity gains, including up to a 61.5\% reduction in execution time, a 4.7-fold drop in entangling depth and reduced physical qubit counts. Moreover, the harness shortens a distance-five quantum memory schedule by 10.25\% while preserving its signed syndrome checks. On an encoded Steane eigensolver \cite{r25}, a seven-atom strategy cuts complete-job time by 58.1\%, and a 14-atom verifier suppresses conditional logical readout error by more than 500-fold. On the Haituo superconducting processor, the gate-minimum strategy reduces native gate counts from 6.30 to 0.90 per shot, eliminates all controlled-$Z$ gates and brings the terminal energy closer to the target in all four paired comparisons with Qiskit LightCone. QuAND Toffoli and Grover circuits \cite{r48} are further compressed in both operation count and depth. Together, these results establish categorical diagram rewriting as a rigorous, scalable foundation for resource-optimal compilation across near-term and fault-tolerant quantum programs.

\section*{Categorical diagram optimization}

\begin{figure}[tbp]\centering
\includegraphics[width=\linewidth]{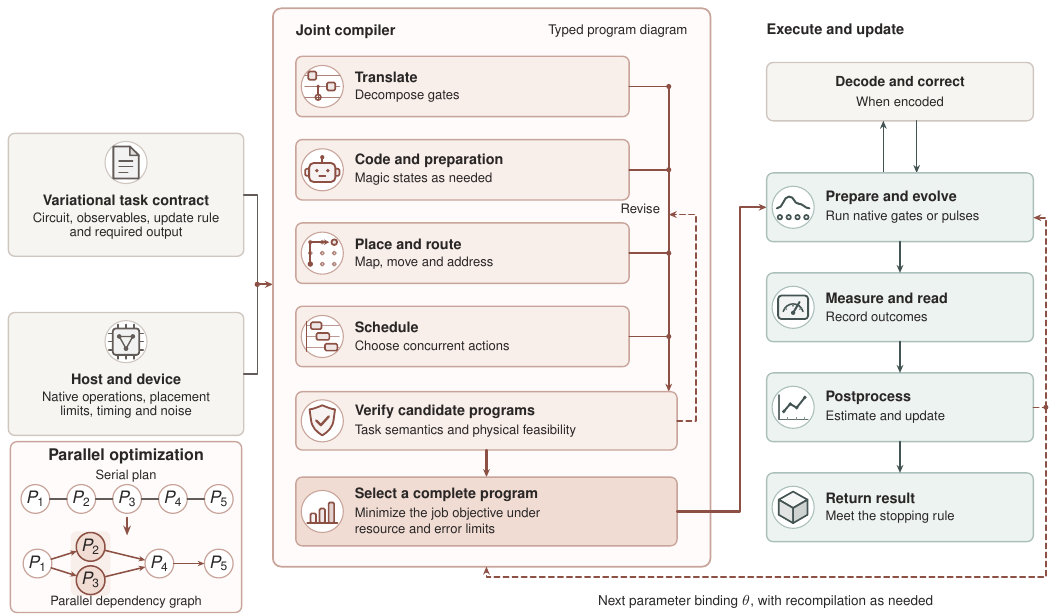}
\caption[Joint compilation of a variational experiment]{\textbf{Joint compilation of a variational experiment.} The task specification supplies observables, a parameter-update rule and a stopping criterion. The hardware platform supplies the host interface and physical constraints. The inset shows how a serial plan can expose parallel work. Once $P_1$ finishes, the independent maps $P_2$ and $P_3$ can run concurrently. Their outputs meet at $P_4$ before $P_5$ runs. Equivalent rewrites of the program diagram return native operations and the classical controller for measurement, correction and parameter selection.}

\label{fig:workflow}
\end{figure}

In our framework, the complete quantum compiler is a composition of maps for gate decomposition, qubit mapping, error correction, routing, scheduling, decoding and classical post-processing. Each map is a morphism between typed interfaces carrying quantum registers and classical records \cite{r7,r8} (Fig.~\ref{fig:workflow}). For independent branches $f_i : X_i \to Y_i$ and $g_i : Y_i \to Z_i$ ($i = 1, 2$), sequential composition ($\circ$) connects matching interfaces, while parallel composition ($\otimes$) combines independent subsystems. The monoidal interchange law,
\begin{equation}
(g_1 \otimes g_2) \circ (f_1 \otimes f_2) = (g_1 \circ f_1) \otimes (g_2 \circ f_2), \tag{1}
\end{equation}
allows the compiler to regroup branches across stage boundaries while preserving their data dependencies. The hardware model determines which operations can execute concurrently, including atomic moves that share optical-tweezer controls. The task contract and hardware model specify the end-to-end diagram and its physical constraints.

Crucially, category theory provides an exact semantic criterion for deciding which cross-stage transformations are valid. Let $f$ denote a diagram region and $k$ its legal downstream continuation, encompassing all subsequent measurements, decoders and adaptive feedback. Any terminal event test $E$ pulls back along the ideal quantum--classical channel $K_k$ to an effective test $K_k^* E$ at the output of $f$. For an exact rewrite, $f'$ must preserve the probabilities of the specified events on all reachable task inputs, including joint correlations with spectator registers outside the rewritten region (Methods). Once semantic equivalence is certified by this categorical pullback, candidate schedules are ranked directly on their physical timing, resource footprint and noisy output quality.

For the reconstructed distance-five GRAIL neutral-atom memory \cite{r45}, the $X$-basis host completes five rounds of syndrome extraction in 6.461092 ms. The harness completes the same task in 5.798957 ms, a 10.25\% reduction. It preserves the signed labelled syndrome checks and the zero noiseless false-detection rate of the host. Four of the 24 contact-layer permutations meet the semantic contract, and the selected program attains the minimum execution time over those four (Supplementary Section~S2).

On the archived Haituo four-spin program at zero rotation, the harness replaces the 11-gate host circuit with one native gate and preserves the signed $X$-readout distribution on all six logical input states. Across the complete adaptive job, the joint distribution of selected angles and fresh readouts agrees with the host to within $1.6\times10^{-14}$ in total variation (Supplementary Section~S6.2). Algorithm 1 verifies the task contract before ranking physical programs.

\section*{Compilation optimization for neutral-atom arrays}

\begin{figure}[tbp]\centering
\includegraphics[width=.94\linewidth]{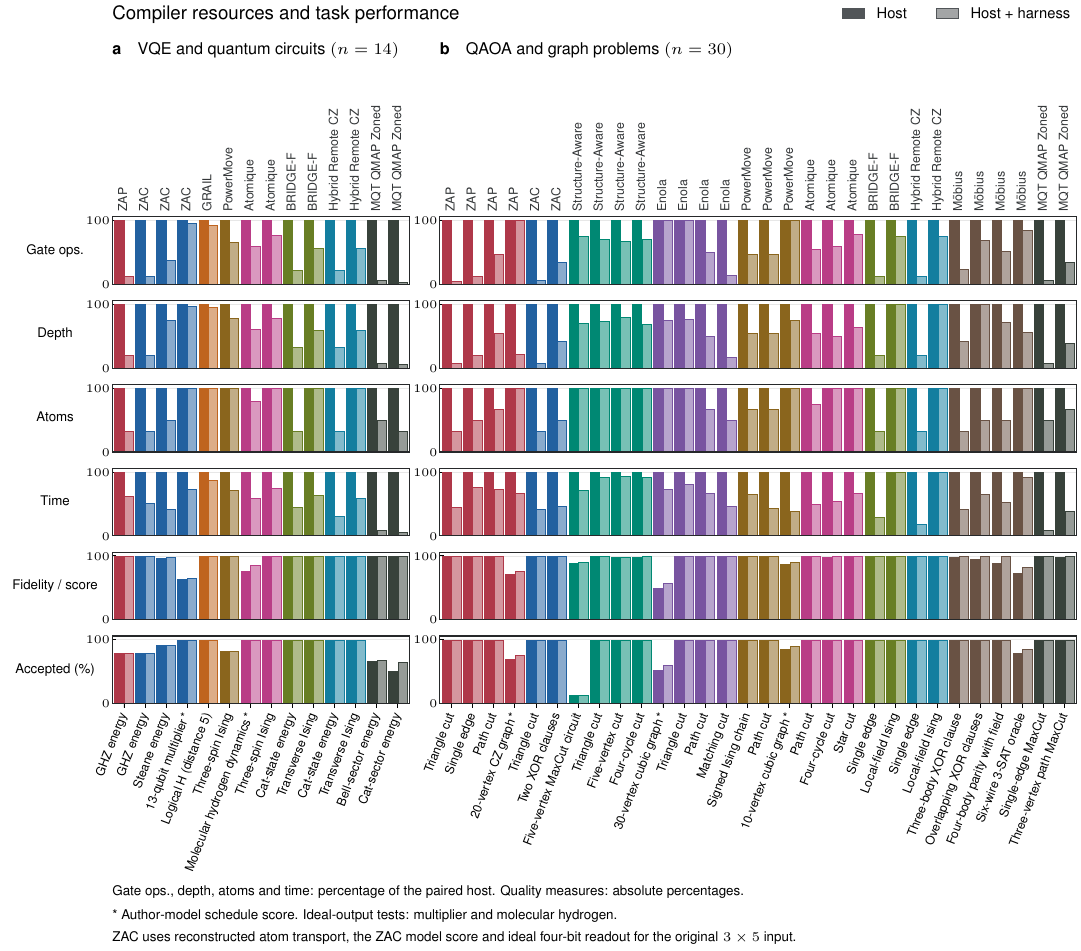}
\caption{\textbf{Physical resources and task outcomes on eleven neutral-atom pipelines. a}, Fourteen eigensolver and quantum-circuit comparisons. \textbf{b}, Thirty QAOA and graph-problem comparisons. Bars compare the program produced by each labelled host workflow with the program produced by the same workflow with the harness, evaluated on the same task and device model. The first four rows give native gate applications, depth, physical atoms and time as percentages of the corresponding host value. Application jobs count operations per attempted shot and sum dependency layers over the complete job. Published circuit benchmarks count operations and layers of the specified block. The time row uses the gate, transport, pulse or slot clock defined for that pair. The last two rows give absolute percentages. Asterisks identify author-model schedule scores. The acceptance row includes joint survival and graph-state verification for the three CZ graphs, the ideal four-bit product on the published multiplier input, mean ideal target-state projection for molecular hydrogen, and mean phase-test success for the M\"obius oracle. The GRAIL logical-H fidelity uses the worst of four signed inputs; its acceptance uses the archived two-basis decoder benchmark. Source data give the input ensemble, endpoint and noise model for each pair.}

\label{fig:host-four}
\end{figure}

We compared the programs produced by eleven neutral-atom host workflows with their harness-optimized counterparts. The host workflows cover zoned arrays \cite{r38,r39,r40,r41}, dynamic scheduling and transport \cite{r37,r42,r43,r44}, and dual-species or multiqubit-gate architectures \cite{r45,r46,r47}. Each pair uses the same input circuit, device model and task criteria. Figure~\ref{fig:host-four} shows 36 variational jobs and eight published reference benchmarks. The Supplementary Information reports six additional application jobs.

On the published circuit benchmarks, the harness lowers physical costs and increases output fidelity relative to the host programs.

\textbf{Zoned-array and transport compilers:} Rescheduling the 30 CZ gates of ZAP's 20-vertex graph \cite{r38} compressed entangling depth by 4.7-fold (from 14 to three layers) and shortened modelled execution time by 32.6\% (from 5.576 to 3.756 ms), lifting schedule fidelity from 70.80\% to 76.17\% and joint survival-and-stabilizer probability from 68.70\% to 75.09\%.

\FloatBarrier

\begin{figure}[!ht]\centering
\includegraphics[width=.96\linewidth]{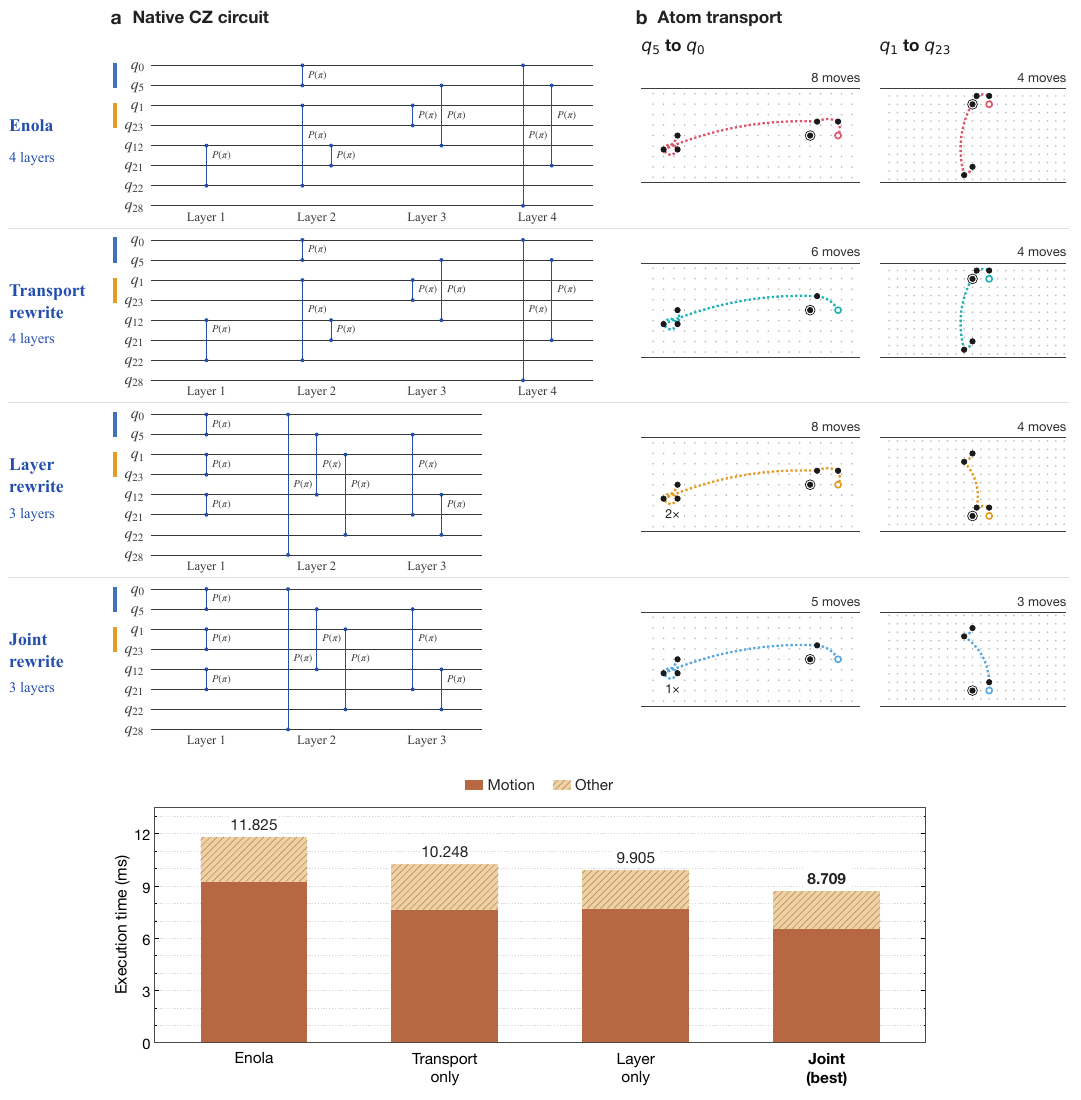}
\caption{\textbf{Joint compilation on Enola's 30-atom cubic graph. a}, Circuit excerpts show eight of the 45 CZ gates on the same eight wires. \textbf{b}, Final transfers before the selected CZ gates. Black rings mark stationary partners, open circles mark deposit sites and multipliers count round trips. \textbf{c}, Modelled execution time for the complete program. Other includes trap switching and Rydberg pulses. The host Enola program and the harness output take 11.825 and 8.709 ms, respectively, a 26.4\% reduction.}
\label{fig:enola}
\end{figure}

On Enola's 30-vertex cubic graph \cite{r43}, the harness compresses the entangling schedule from four layers to three and coordinates the transport schedule with the new gate order. The modelled execution time falls from 11.825 ms for the Enola host program to 8.709 ms for the harness output, a 26.4\% reduction. The author-model schedule fidelity rises from 49.93\% to 57.77\%, and the joint survival-and-stabilizer probability rises from 52.12\% to 60.66\%.

The Enola host places the CZ gates on $(q_0,q_5)$ and $(q_1,q_{23})$ in the second and third layers, respectively. The harness places both gates in the first layer (Fig.~\ref{fig:enola}a). In the final transfers before these gates, the moving atoms $q_5$ and $q_1$ use five and three moves in the harness program, down from eight and four in the host (Fig.~\ref{fig:enola}b). Across the array, the harness reduces the number of collective moves from 247 to 174 and modelled transport time from 9.228 to 6.517~ms (Fig.~\ref{fig:enola}c).

On PowerMove's 10-vertex MaxCut graph \cite{r44}, entangling depth fell from four layers to three, collective moves dropped from 17 to eight and execution time plunged by 61.5\% (from 2.087 to 0.803 ms), elevating author-model fidelity from 87.29\% to 90.72\% and increasing the probability of joint survival and stabilizer verification from 85.68\% to its model optimum of 89.82\%.

\textbf{Multiqubit, structure-aware and dynamic-routing compilers:} On the six-wire Möbius 3-SAT oracle \cite{r47}, native gates fell from 19 to 16, circuit layers dropped from 16 to 9, and time fell from 2.843 to 2.622 ms, boosting normalized Choi fidelity from 72.68\% to 82.15\% and mean phase-test success over 192 coherent inputs from 78.72\% to 85.75\%---certifying the simultaneous optimum of both quality metrics within the registered device model. On Structure-Aware's five-vertex MaxCut circuit \cite{r42}, gate count fell from 37 to 28, depth from 24 to 17 and duration from 36 to 26 slots, increasing process fidelity from 88.70\% to 90.85\% and maximum-cut probability from 12.4803\% to 12.5242\%. On ZAC's 13-wire multiplier \cite{r39}, native gates fell from 93 to 89, depth from 42 to 41 and gate-and-motion time from 9.486 to 6.906 ms. The schedule score rose from 63.67\% to 65.18\%. On Atomique's molecular hydrogen dynamics \cite{r37}, the harness attained the four-atom minimum (versus five for the host), cutting native gates from 71 to 42, depth from 56 to 34 and execution time from 67.726 to 40.038 ms while raising fidelity from 75.33\% to 84.88\%.

All 44 comparisons displayed in Fig. 2 improve on at least three of the six reported metrics. Native operation counts fall in 40 comparisons, reported circuit depth in 41, peak physical occupancy in 25 and host-defined execution time in 42 (median reduction 39.45\%). Task-specific fidelity improves in 41 comparisons. Task acceptance increases in 36 comparisons. Supplementary Section~S11 gives the paired changes for each program.

Across the 42 application jobs, the harness selected a Pareto-optimal program from each task's admissible catalogue. At the registered numerical precision, 29 programs attained the individual optima for all six metrics simultaneously: native operations, depth, peak atom occupancy, execution time, fidelity and acceptance. All 42 attained the time optimum, and 37 reduced execution time relative to the host. These comparisons comprise 24 jobs on upstream compiler stages and 18 on literature reconstructions (Supplementary Section~S10).

\begin{figure}[tbp]\centering
\includegraphics[width=.92\linewidth]{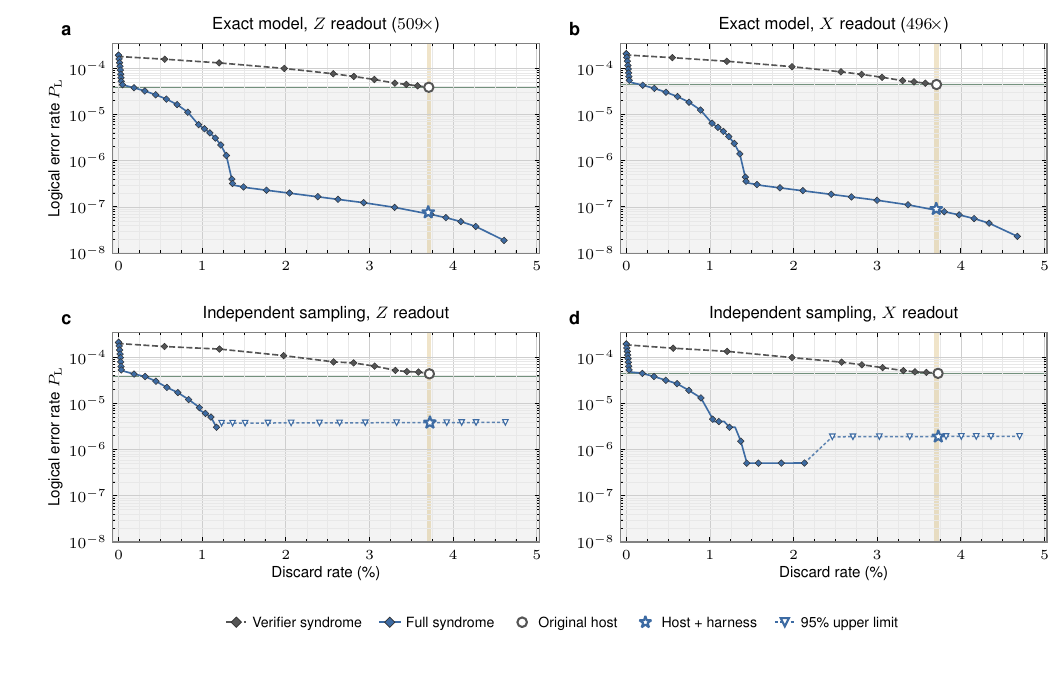}
\caption{\textbf{Logical readout error versus discard rate for a Steane verifier.} \textbf{a,b}, Exact probabilities under the native Pauli noise model for a 14-site, distance-three Steane circuit measured in \(Z\) at rotation zero or in \(X\) at rotations \(\pm\pi/2\). The two \(X\) settings have identical corrected error laws. Each curve joins deterministic choices of retained syndromes ranked by their conditional error, using four verifier bits (grey) or the full seven-bit record (blue). The original host accepts the zero verifier record (open circle). At the same allowed discard rate (gold line), the harness selects a discrete mask (star), reducing conditional error by factors of 509 and 496. Grey shading marks errors at or below the original model value. \textbf{c,d}, Paired decoding of independent simulated attempts at each rotation (Supplementary Section~S3). Filled markers show observed frequencies. Open triangles mark the pointwise 95\% exact binomial upper endpoints for zero observed errors. Dotted blue segments connect points involving an upper endpoint. The star is plotted at the selected mask's upper endpoint. The source data include intervals for all masks. For the host, empirical error probabilities among the retained \(Z\) and pooled \(X\) readouts were $4.36\times10^{-5}$ and $4.47\times10^{-5}$, respectively. Both harness counts were zero.}
\label{fig:logical}
\end{figure}

Joint optimization across quantum transport and classical decoding yields even sharper breakthroughs in fault-tolerant variational workflows. We examined a seven-qubit Steane eigensolver \cite{r25} in which optical tweezers shuttle atoms between fixed traps and interaction zones \cite{r12,r39}, tightly coupling verification circuits, transport trajectories, syndrome records and retry counts. At the zero-angle $Z$ setting using the 14-atom verifier, jointly optimizing the retained syndrome mask and classical sign decoder slashed the exact Pauli-model logical error by \textbf{509-fold}, from $3.88 \times 10^{-5}$ to $7.62 \times 10^{-8}$ at the host's discard rate (and by 496-fold for $X$ readout; Fig.~\ref{fig:logical}a,b). Independent stabilizer sampling yielded 42 wrong signs for the host and none for the harness in the retained zero-angle readouts (95\% upper bound $3.83\times10^{-6}$ for the harness; Fig.~\ref{fig:logical}c,d). A larger independent sample resolved a drop in conditional error probability from $3.86\times10^{-5}$ to $7.35\times10^{-8}$, a \textbf{526-fold reduction} (95\% confidence interval 312--964). The two $X$ settings gave reductions by factors of 641 and 672 (Supplementary Table~S2).

For the complete Steane job, the harness selects the time-optimal program from 37 feasible configurations among the 5,832 candidates evaluated under the host's delivery and risk constraints. Relative to the host, the selected program reduces peak occupancy from 14 atoms to seven and complete-job time from 2,614.86 to \textbf{1,095.58 ms}, a \textbf{58.1\%} reduction. Including retries, mean native operations per attempted shot fall from 58.79 to 21.81 and the expected number of attempts per job from 406.46 to 396.13. On the separate distance-five logical-$H$ benchmark (Fig.~\ref{fig:host-four}), the harness lowers mean native gate count by 7.95\% at the same 74-atom occupancy. Pulse depth falls from 80 to 76 and mean schedule duration from 7.959 to 6.946 ms. The minimum decoded-distribution fidelity over four signed inputs rises from 99.909\% to 99.939\%, and the mean logical parity accuracy over the two bases rises from 99.931\% to 99.949\%.

\section*{Validation across diverse variational quantum tasks}

\begin{figure}[tbp]\centering
\includegraphics[width=\linewidth]{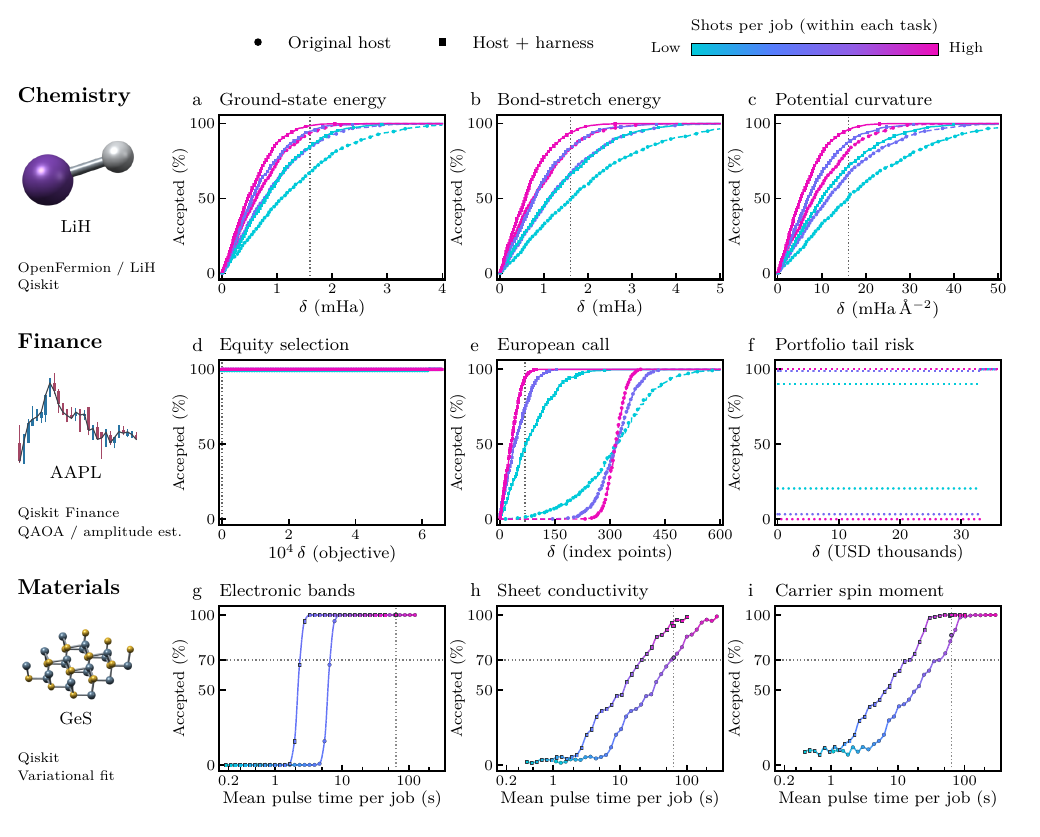}
\caption{\textbf{Accuracy and pulse time across nine applications.} Filled circles denote the host and filled squares denote the host with harness. The shared colour scale is logarithmic in total shots per complete job and spans the budget range of each task. \textbf{a--c}, Acceptance versus error tolerance for LiH ground-state energy, bond-stretch energy and potential curvature. Each matched shot budget includes 1,024 jobs per program. \textbf{d--f}, Equity selection, European call value and portfolio tail risk, with 512 jobs per program and budget. In f, dense points sample the empirical acceptance curve across tolerances. Dotted vertical lines in a--e mark task tolerances. \textbf{g--i}, Acceptance versus mean programmed pulse time per GeS job for electronic bands, sheet conductivity and carrier spin moment. Each point summarizes 512 validation jobs per program. The horizontal reference marks 70\% acceptance. The panels include an independent confirmation near the 64-s guide. Connecting curves guide the eye.}
\label{fig:applications}
\end{figure}

To test end-to-end generality across real-world application domains, we compiled nine variational workflows---three LiH molecular energy tasks, three quantitative finance estimators and three electronic-property calculations for monolayer GeS---through a shared Qiskit, OpenQASM, MLIR and Pulser stack targeting a rubidium neutral-atom processor \cite{r4,r35,r36} (Fig.~\ref{fig:applications}). Within the categorical diagram, the harness jointly fused state preparation with readout-basis rotations, reallocated shots across observables by estimated variance and rewrote how financial payoff thresholds map onto the measured objective qubit. Each estimator was evaluated against its task observable and accuracy target at fixed sampling budget.

At each of the three sampling budgets, we ran the host program and the harness output with matched shot counts. The harness improved estimation accuracy and reduced physical costs across the paired simulations.

\textbf{Quantum chemistry (LiH):} At the middle budget (1,024 jobs per task), qualifying estimates rose from 859 to \textbf{973} for ground-state energy, from 681 to \textbf{855} for bond stretching and from 677 to \textbf{897} for potential curvature (Fig.~\ref{fig:applications}a--c). Terminal shot allocation minimized conditional variance across all 117 binding--budget combinations. With the three curvature bindings fixed at unit scale, both allocations gave the same ideal mean, $0.32057814~\mathrm{Ha}\,\text{\AA}^{-2}$. Redistributing the fixed terminal shot budget reduced the variance by 61.9\%. On the three-site energy circuit, the mean native gate count per shot fell from 27.98 to 24.00, including 8.00 and 6.48 CZ gates, respectively. All three LiH tasks used fewer native gates, CZ gates, layers and pulses per shot and less programmed pulse time per job (Supplementary Section~S11). Mean coherent process fidelity rose from 99.9281\% to 99.9386\% across the 20 of 48 energy settings with aligned unitaries.

\textbf{Quantitative finance:} At 512 shots per European call-pricing job, qualifying estimates jumped from \textbf{0 to 378 of 512} (+73.83 percentage points; simultaneous 95\% CI [66.04, 79.62]), while native gates per shot plunged from 615 to 95, active sites fell from five to three, depth fell from 394 to 69.5 layers and output-flag fidelity rose from 0.98157 to 0.99990 (Fig.~\ref{fig:applications}e). At 1,024 shots per portfolio tail-risk job, qualification surged from \textbf{17 to 506 of 512} (+95.51 percentage points; 95\% CI [90.56, 97.85]), slashing gates per shot from 1,466.25 to 95.50, active sites from six to three and depth from 864.75 to 66.5 layers while raising output-flag fidelity from 0.96903 to 0.99947 (Fig.~\ref{fig:applications}f). Exact summation certified the qualification-probability optimum over 16 call-pricing policies and bounded the gap to that optimum over 256 tail-risk policies by $9.20 \times 10^{-93}$. The call-pricing and tail-risk programs also reduced CZ count, pulse count and complete-job pulse time (Supplementary Section~S11). Equity selection maintained 512 of 512 accuracy at 29 gates per shot (Fig.~\ref{fig:applications}d). To verify out-of-distribution generalization, we froze the rewrite rules and ran a blind test across 24 distinct financial contracts spanning two half-year return distributions (1,024 paired jobs per contract): at the 95\% value-at-risk quantile, all eight contracts improved by \textbf{59.86--66.41 percentage points}, with every gain retaining a strictly positive lower confidence bound after simultaneous correction across all 24 contracts.

\textbf{Condensed-matter physics (monolayer GeS):} Across band structure, sheet conductivity and carrier spin moment, the harness preserved identical calibrated readout laws while cutting programmed pulse duration by \textbf{63.8--64.6\%} at the middle budget, achieving the exact minimum pulse time on every adaptive history among registered implementations. On one active site the three tasks used 0.997--0.999 native gates per shot on average, down from 1.964--1.991, with lower mean depth and fewer pulses per shot for each observable (Supplementary Section~S11). Sweeping sampling budgets to measure time-to-accuracy (Fig.~\ref{fig:applications}g--i), reaching >70\% lower-bound reliability required 2.736 s versus 7.705 s for electronic bands, 50.431 s versus 141.294 s for sheet conductivity and 25.216 s versus 72.621 s for spin moment---saving \textbf{64.3--65.3\%} of device time. Conversely, when both compilers were calibrated to equal elapsed pulse time (\textasciitilde{}63.7 s over 512 fresh jobs), the harness lifted sheet-conductivity qualification from 71.48\% to \textbf{92.77\%} (+21.29 percentage points; 95\% CI [12.61, 29.53]) and elevated spin-moment qualification from 86.52\% to \textbf{100\%} (+13.48 percentage points; 95\% CI [8.71, 17.91]).

\FloatBarrier

\section*{Compilation optimization for superconducting qubit systems}

\begin{figure}[!ht]\centering
\includegraphics[width=\linewidth]{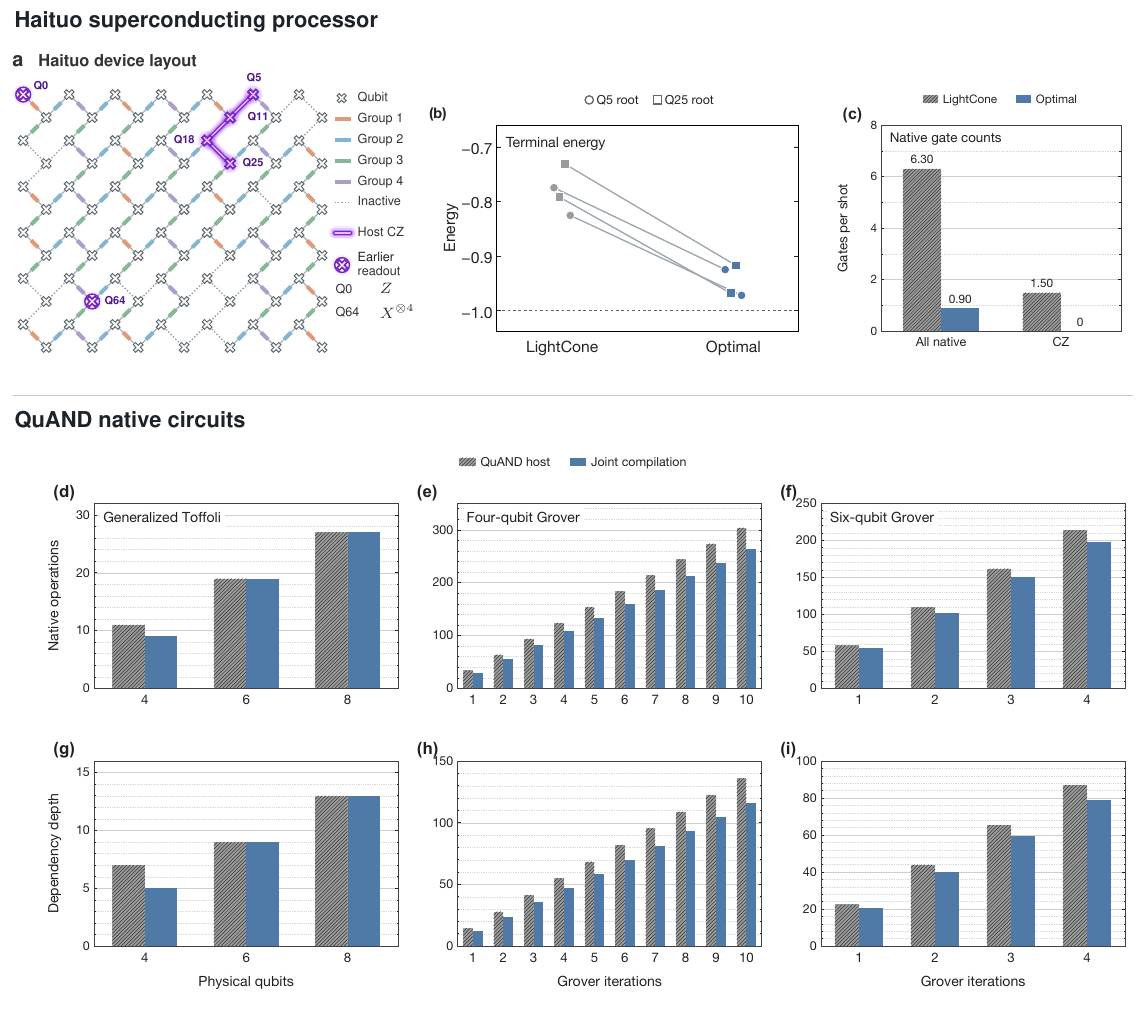}
\caption{\textbf{Haituo hardware execution and QuAND circuit compilation.} \textbf{a}, The violet links locate the four-site LightCone chain. The rings at Q0 and Q64 locate the readouts of the earlier independent deployment. \textbf{b}, Each line joins the terminal energies of the Qiskit LightCone host program and the gate-minimum harness program in one of four interleaved blocks with the same execution calibration ID. Circles and squares denote chain roots Q5 and Q25, respectively. The dashed line marks the target energy of $-1$. In each matched block the two compilers share the root site, Q5 or Q25, on the same chain. Each arm uses four training angles, two observables per angle and 1,024 shots per setting. Each arm repeats both measurements at its selected angle using fresh shots. Mean absolute terminal error across the four blocks was 0.2192 for LightCone and 0.0546 for the minimum-gate strategy. \textbf{c}, Mean native gates per shot over training and terminal readout. LightCone used 6.30 gates (4.80 single-qubit gates and 1.50 CZ gates). The gate-minimum strategy used 0.90 single-qubit gates and zero CZ gates. \textbf{d--f}, Native operation counts for the published Toffoli and Grover constructions and the harness outputs, compiled in the same QuAND gate set. \textbf{g--i}, Corresponding dependency depths. Grover bars average over all 16 or 64 marked words at fixed query count.}
\label{fig:direct-hardware}
\end{figure}

We next demonstrated that categorical joint compilation translates directly to noisy superconducting hardware and auxiliary-level native gate sets. On the 84-site Haituo superconducting processor, we compiled a four-spin variational energy problem governed by $Z_0$ and $X_0 X_1 X_2 X_3$ (Fig.~\ref{fig:direct-hardware}). Within the reachable preparation subspace, the harness exploited the encoding $V|b\rangle = |bbbb\rangle$, which maps $V^\dagger Z_0 V = Z$ and $V^\dagger X^{\otimes 4} V = X$, coupling preparation, basis rotation and classical scoring so that each observable is measured on a single physical qubit. The identity $H R_y(\theta) = Z R_y(\theta - \pi/2)$ absorbs the basis change into the preparation pulse, since the final $Z$ preserves computational-basis probabilities. The resulting program attains the native gate-count lower bound on each of the four possible terminal branches.

\begingroup\interlinepenalty=10000
We compared the complete program produced by Qiskit LightCone with the gate-minimum program produced by the harness in four interleaved blocks within one calibration window (Fig.~\ref{fig:direct-hardware}b). Both programs used the same four-site chain, the same root site within each block and 1,024 shots at each circuit setting. Each selected its own angle from the same four values and used fresh shots to estimate the terminal energy. The joint strategy came closer to the target of $-1$ in every block. Mean absolute error fell from 0.21924 to \textbf{0.05459}, a reduction of \textbf{75.1\%} (Supplementary Table~S7). The harness reduced peak occupancy from four physical qubits to one and native gates per shot from 6.30 to \textbf{0.90}. Single-qubit gates fell from 4.80 to 0.90 per shot and controlled-$Z$ gates from 1.50 to zero (Fig.~\ref{fig:direct-hardware}c).\par\endgroup

Beyond two-level qubit encodings, we applied the harness to the superconducting qutrit QuAND architecture \cite{r48}, which encodes logical AND operations in an auxiliary level to synthesize linear-depth generalized Toffoli and Grover circuits (Fig.~\ref{fig:direct-hardware}d--i). Against the published construction in the same QuAND gate set, the harness reduced the four-qubit Toffoli circuit from 11 to \textbf{9 native operations} and from 7 to \textbf{5 dependency layers} while preserving all five two-site interactions. Under the host caps on two-site operations and depth, enumeration over the 27-action native alphabet certified nine operations as minimal and five layers as the minimum depth at that count. For six- and eight-qubit Toffoli circuits, the published constructions attain the certified entangling-sequence operation minima. Crucially, across repeated Grover oracle iterations (verified over all 416 combinations of marked word and iteration count for four- and six-qubit registers), cross-boundary simplification saved an average of \textbf{4 native operations and 2 dependency layers per iteration}, proving that categorical boundary optimization compounds systematically with algorithm depth.

\FloatBarrier

\section*{Discussion}

We formulate the end-to-end quantum compiler as a composable diagram of typed maps. The diagram places gate synthesis, qubit mapping, error correction, routing, scheduling, decoding and post-processing under a common task contract. It exposes how an upstream choice changes the physical realizations available downstream. The harness uses these dependencies to rewrite the diagram and selects a program by the physical cost of the complete job. On Enola's 30-vertex cubic graph, this approach reduces modelled execution time from 11.825 ms for the host to 8.709 ms for the harness output.

The categorical harness serves two roles. It verifies task semantics by pulling terminal observables back along the downstream quantum--classical channels, preserving the specified syndrome checks on GRAIL and the signed readout laws on Haituo. It also separates diagram optimization from hardware-specific implementation. Across neutral-atom arrays, Steane encodings and superconducting processors, the harness improves on the corresponding host programs in gate count, depth, qubit occupancy, execution time or logical error. In the paired Haituo experiment, the harness program reduced mean absolute terminal-energy error by 75.1\% and eliminated controlled-$Z$ gates relative to the Qiskit LightCone host. It improved qualification on 13 of 24 blinded financial contracts. With the rewrite rules and verifier frozen, the mean native gate count on 32 new Ising measurement settings fell from 149 to 39.375 per circuit invocation.

The same categorical harness can extend beyond variational loops to broader fault-tolerant workloads. Platform adapters specify native gate sets, atom-transport rules and syndrome decoders. Extending these interfaces to new hardware architectures and higher-distance codes would allow the same verification and search algorithms to optimize logical operations and their physical implementations together.

\section*{Methods}

\subsection*{Task observables and compiler interfaces}

The task contract $C$ specifies target observables, parameter updates, termination criteria and acceptance tolerances. The hardware platform $H$ provides the executable host program $B$, its classical controller, native operations, calibration data and legal physical rewrites. The harness constructs its output $P$ for the same task and hardware. We compare $B$ and $P$ under matched input, execution-budget and evaluation conditions. Typed interfaces specify quantum registers, their ordering and encoding, and classical information passed downstream.

Every compilation stage is represented as a morphism between typed interfaces within a symmetric monoidal category \cite{r7,r8}, supporting sequential composition $g \circ f$ for $f : X \to Y$ and $g : Y \to Z$ alongside parallel composition $f_1 \otimes f_2$ on compatible resources. The scheduler validates register disjointness, control-line sharing, timing constraints and classical data availability. A cross-stage rewrite replaces a region of the diagram with a region of the same interface type. A single objective scores the complete program from decomposition and mapping through routing, error correction, scheduling, decoding and classical post-processing.

Let $K_f$ denote the ideal quantum--classical state-and-record transformation induced by stage $f$, and $K_f^*$ its adjoint pullback on a test. For any terminal test $\lambda$ and legal continuation $k$, sequential composition satisfies
\begin{equation}
K_{k \circ f}^* \lambda = K_f^* K_k^* \lambda. \tag{2}
\end{equation}
For $f : X \to Y$ and terminal interface $D$, let $\operatorname{Cont}_C(X, D)$ denote the task's legal continuations (with $k \circ f$ legal whenever $k$ appears in the diagram), and let $W_X$ be the span of pulled-back terminal tests. The commutative diagram
\begin{equation}
\begin{array}{ccc}
\operatorname{Cont}_C(Y, D) & \xrightarrow{k \mapsto K_k^* \lambda} & W_Y \\
\downarrow{-\circ f} & & \downarrow{K_f^*} \\
\operatorname{Cont}_C(X, D) & \xrightarrow{h \mapsto K_h^* \lambda} & W_X
\end{array} \tag{3}
\end{equation}
expresses how downstream tests compose. For an exact region replacement $f \mapsto f'$, spectator register $R$, reachable joint input $\rho$ and any downstream controller test $E$ (including joint classical records), the verifier enforces
\[
\operatorname{tr}\!\left[E (K_f \otimes \operatorname{id}_R)(\rho)\right] = \operatorname{tr}\!\left[E (K_{f'} \otimes \operatorname{id}_R)(\rho)\right].
\]
Finite classical transition kernels are checked exactly, while quantum adapters certify effect equalities over reachable preparations, continuations and spectators (such as the six signed Pauli eigenstates spanning the logical qubit in the four-spin replay, or multi-round signed detector parities in GRAIL). For estimators with variable shot allocation, the contract fixes the target statistic and sampling budget. The compiler evaluates the resulting estimator law under each allocation (Supplementary Section~S10).

\subsection*{Synthesis and optimality}

The harness can evaluate independent candidates in parallel or explore the diagram through iterative updates. Each candidate is evaluated as a complete program against the same task contract, hardware constraints and physical objective. Exhaustive coverage or valid bounds on remaining candidates certify the selected optimum (Algorithm~1 and Supplementary Section~S10.2).

For any feasible program $P$, let $m(P) = (G, Q, D, T, -F, -A)$ collect its native gate count, peak physical occupancy, dependency depth, execution time, fidelity and acceptance rate. In multiobjective comparisons, host $B$ sets resource caps $G \le G_B$, $D \le D_B$, $T \le T_B$ and $Q \le \min(Q_B, Q_{\text{device}})$, with identical delivery, risk and input-distribution contracts across policies. Writing $x \prec y$ when $x_i \le y_i$ for all coordinates with at least one strict inequality, upon closure the harness returns one executable witness per distinct Pareto-optimal vector, allowing users to select an operating point (for example, minimum pulse time at fixed accuracy).

For scalar objectives $J$ with infimum $J^\star$ over the declared feasible domain, certified upper cost $U$ for a feasible program $P$, and unresolved search regions $\mathcal{A}$, a region $S$ is closed upon infeasibility or when its valid lower bound $\ell(S)$ reaches $U$, yielding the certified optimality gap
\begin{equation}
L = \min\!\left\{U, \min_{S \in \mathcal{A}} \ell(S)\right\}, \qquad 0 \le J(P) - J^\star \le U - L, \qquad J(P) \le U. \tag{4}
\end{equation}

\begin{algorithm}[H]\LinesNotNumbered
\caption{Joint synthesis of native programs and their resource--quality trade-offs}\label{alg:joint}
\KwIn{Task contract $C$, hardware platform $H$ and host program $B$ (with adapter supplying native operations, feasible controls, search domain and verifier).}
\KwOut{Verified executable witnesses, covered domain and bounds on unresolved regions.}
\setlength{\linewidth}{\hsize}

\begin{enumerate}[leftmargin=1.5em,itemsep=3pt,topsep=4pt]
\item Construct the typed categorical diagram of $B$ from $C$ and $H$, registering reachable inputs, downstream tests and physical constraints, and composing independent branches via $(g_1 \otimes g_2) \circ (f_1 \otimes f_2) = (g_1 \circ f_1) \otimes (g_2 \circ f_2)$.
\item Initialize the search domain root, verify $B$ first and store its metric vector in the witness archive $\mathcal{V}$.
\item Propose a same-type replacement $f'$ for region $f$ (via deterministic rules, catalogues or optional model proposals). For each legal continuation $k$, protected terminal effect $E$, spectator $R$ and reachable joint input $\rho$, compute $E_Y = (K_k \otimes \operatorname{id}_R)^* E$ and verify $\operatorname{tr}[E_Y (K_f \otimes \operatorname{id}_R)(\rho)] = \operatorname{tr}[E_Y (K_{f'} \otimes \operatorname{id}_R)(\rho)]$.
\item Lower the verified diagram to native program $P$ and classical controller; check connectivity, timing, risk and delivery; enforce $(G, D, T) \le (G_B, D_B, T_B)$ and $Q \le \min(Q_B, Q_{\text{device}})$; evaluate $v = m(P)$.
\item If some $w \in \mathcal{V}$ satisfies $w \preceq v$, retain $w$; otherwise discard witnesses strictly dominated by $v$ and insert $(v, P)$ into $\mathcal{V}$.
\item Prune region $S$ upon infeasibility (including lower bounds exceeding caps) or whenever a verified witness $w \in \mathcal{V}$ dominates all feasible completions in $S$ ($\forall i,\; w_i \le b_i(S) \le m_i(P)$).
\item Otherwise partition $S$ into nonempty child regions covering all feasible completions and repeat steps 3--6.
\item Remove regions certified infeasible or dominated by $\mathcal{V}$. When all regions are closed, return the certified Pareto frontier. At the budget limit, return $\mathcal{V}$ and the bounds on any open regions (equation (4) for a scalar objective).
\end{enumerate}
\end{algorithm}

\subsection*{Physical costs and validation}

For each circuit, we count active physical sites, native operations by arity and native dependency layers. Over an execution history $h$, let $n_s(h)$ denote the invocations of setting $s$ (including shots and retries) and $g_s$ the native operations per invocation. The expected complete-job gate count and the mean gate count per executed shot are
\begin{equation}
G(P) = \sum_h \Pr(h \mid P,H)\sum_s n_s(h)g_s,\qquad \bar g(P)=\frac{G(P)}{\sum_h\Pr(h\mid P,H)\sum_s n_s(h)}. \tag{5}
\end{equation}
For recorded shots the weights are the observed frequencies of the execution histories. Peak occupancy counts the physical sites occupied at the same time. For compiled circuits evaluated without sampling, we give the resources of one execution. Supplementary Section~S11.3 gives the underlying budgets and cumulative counts. Time ratios use each host's documented clock, distinguishing driven pulse durations, scheduled atom transport and waveform segments \cite{r12,r35}. Neutral-atom benchmarks use registered host implementations or literature reconstructions (GRAIL with Cs data and Rb ancilla atoms \cite{r45}; BRIDGE-F with Rb data and Cs relays \cite{r46}; ZAC lowering and Stim stabilizer readout for Steane \cite{r25,r39}).

For the nine variational applications, Qiskit, OpenQASM 2.0, MLIR and Pulser targeted a common rubidium model ($4.5\;\mu\text{m}$ site spacing, 0.9999 single-qubit and 0.999 two-qubit instruction factors, 0.995 readout accuracy) \cite{r4,r35,r36}, with policies frozen at the middle budget and validated on independent paired simulation streams (1,024 jobs per LiH task, 512 per financial task, 128 per GeS task per budget, plus 512 jobs per operating point in the GeS time-to-accuracy sweep). On Haituo, the two programs were run in a prespecified interleaved order on the Q5--Q11--Q18--Q25 chain, with Q5 and Q25 each serving as the common root in two blocks. Each of four training angles used 1,024 shots per observable, followed by two fresh 1,024-shot terminal batches at the angle minimizing the training energy of each program. All 80 hardware receipts carried the same calibration identifier. From the two terminal parity counts we computed $\widehat E=-0.8\langle Z_0\rangle-0.6\langle X^{\otimes4}\rangle$ and combined two exact 97.5\% binomial intervals for conditional coverage of at least 95\% (Supplementary Table~S7). Supplementary Sections~S3 and S10 report the matched readout and search controls, including 58 Qiskit optimization-level-3 settings compiled against deterministic Pauli pullback \cite{r6}, and the Mapomatic and \texttt{VF2PostLayout} placement controls.

\subsection*{Research software assistance}

The authors used OpenAI GPT-6.2 with OpenQuantum and QwenQPU for code development, analysis checks and manuscript editing. GPT-6.2 Sol assisted with the source for Fig.~\ref{fig:workflow}. The nine-application search used programmed candidate families and zero external model calls. The Supplementary Information records proposal and verification costs for the separate model-assisted controls.

\section*{Data and code availability}

The data supporting the findings of this study, analysis code and reproduction materials are available from the corresponding author, Yichi Zhang (\href{mailto:zhangyichi@sxu.edu.cn}{zhangyichi@sxu.edu.cn}), upon reasonable request. Compiler Harness can be downloaded from the author\textquotesingle s GitHub repository: \url{https://github.com/15735121580-jpg/wangximo-keyan/tree/main/openquantum-vqa-harness}.

\FloatBarrier

\section*{Acknowledgements}

This work was supported by the National Natural Science Foundation of China (Nos.~12574375 and 12004231), the Fundamental Research Program of Shanxi Province (Grant No.~202203021211301), and the Research Project Supported by Shanxi Scholarship Council of China (Nos.~2023-028 and 2022-014).


{\small
\begin{thebibliography}{99}
\setlength{\itemsep}{0pt}\setlength{\parsep}{0pt}
\bibitem{r1} Tucci, R. R. A rudimentary quantum compiler. Preprint at \href{https://arxiv.org/abs/quant-ph/9805015}{arXiv:quant-ph/9805015} (1998).
\bibitem{r2} Svore, K. M., Aho, A. V., Cross, A. W., Chuang, I. L. \& Markov, I. L. A layered software architecture for quantum computing design tools. \emph{Computer} \textbf{39}(1), 74--83 (2006). \href{https://doi.org/10.1109/MC.2006.4}{doi:10.1109/MC.2006.4}.
\bibitem{r3} Häner, T., Steiger, D. S., Svore, K. \& Troyer, M. A software methodology for compiling quantum programs. \emph{Quantum Sci. Technol.} \textbf{3}, 020501 (2018). \href{https://doi.org/10.1088/2058-9565/aaa5cc}{doi:10.1088/2058-9565/aaa5cc}.
\bibitem{r4} Cross, A. \emph{et al.} OpenQASM 3: a broader and deeper quantum assembly language. \emph{ACM Trans. Quantum Comput.} \textbf{3}(3), Article 12, 1--50 (2022). \href{https://doi.org/10.1145/3505636}{doi:10.1145/3505636}.
\bibitem{r5} Xu, M. \emph{et al.} Quartz: superoptimization of quantum circuits. In \emph{Proceedings of the 43rd ACM SIGPLAN International Conference on Programming Language Design and Implementation} 625--640 (ACM, 2022). \href{https://doi.org/10.1145/3519939.3523433}{doi:10.1145/3519939.3523433}.
\bibitem{r6} Paykin, J. \emph{et al.} PCOAST: a Pauli-based quantum circuit optimization framework. In \emph{2023 IEEE International Conference on Quantum Computing and Engineering} 715--726 (IEEE, 2023). \href{https://doi.org/10.1109/QCE57702.2023.00087}{doi:10.1109/QCE57702.2023.00087}.
\bibitem{r7} Abramsky, S. \& Coecke, B. A categorical semantics of quantum protocols. In \emph{Proceedings of the 19th Annual IEEE Symposium on Logic in Computer Science} 415--425 (IEEE, 2004). \href{https://doi.org/10.1109/LICS.2004.1319636}{doi:10.1109/LICS.2004.1319636}.
\bibitem{r8} Coecke, B., Heunen, C. \& Kissinger, A. Categories of quantum and classical channels. \emph{Quantum Inf. Process.} \textbf{15}, 5179--5209 (2016). \href{https://doi.org/10.1007/s11128-014-0837-4}{doi:10.1007/s11128-014-0837-4}.
\bibitem{r9} Endres, M. \emph{et al.} Atom-by-atom assembly of defect-free one-dimensional cold atom arrays. \emph{Science} \textbf{354}, 1024--1027 (2016). \href{https://doi.org/10.1126/science.aah3752}{doi:10.1126/science.aah3752}.
\bibitem{r10} Barredo, D. \emph{et al.} An atom-by-atom assembler of defect-free arbitrary two-dimensional atomic arrays. \emph{Science} \textbf{354}, 1021--1023 (2016). \href{https://doi.org/10.1126/science.aah3778}{doi:10.1126/science.aah3778}.
\bibitem{r11} Bernien, H. \emph{et al.} Probing many-body dynamics on a 51-atom quantum simulator. \emph{Nature} \textbf{551}, 579--584 (2017). \href{https://doi.org/10.1038/nature24622}{doi:10.1038/nature24622}.
\bibitem{r12} Bluvstein, D. \emph{et al.} A quantum processor based on coherent transport of entangled atom arrays. \emph{Nature} \textbf{604}, 451--456 (2022). \href{https://doi.org/10.1038/s41586-022-04592-6}{doi:10.1038/s41586-022-04592-6}.
\bibitem{r13} Evered, S. J. \emph{et al.} High-fidelity parallel entangling gates on a neutral-atom quantum computer. \emph{Nature} \textbf{622}, 268--272 (2023). \href{https://doi.org/10.1038/s41586-023-06481-y}{doi:10.1038/s41586-023-06481-y}.
\bibitem{r14} Ma, S. \emph{et al.} High-fidelity gates and mid-circuit erasure conversion in an atomic qubit. \emph{Nature} \textbf{622}, 279--284 (2023). \href{https://doi.org/10.1038/s41586-023-06438-1}{doi:10.1038/s41586-023-06438-1}.
\bibitem{r15} Bluvstein, D. \emph{et al.} Logical quantum processor based on reconfigurable atom arrays. \emph{Nature} \textbf{626}, 58--65 (2024). \href{https://doi.org/10.1038/s41586-023-06927-3}{doi:10.1038/s41586-023-06927-3}.
\bibitem{r16} Xu, Q. \emph{et al.} Constant-overhead fault-tolerant quantum computation with reconfigurable atom arrays. \emph{Nat. Phys.} \textbf{20}, 1084--1090 (2024). \href{https://doi.org/10.1038/s41567-024-02479-z}{doi:10.1038/s41567-024-02479-z}.
\bibitem{r17} Bluvstein, D. \emph{et al.} A fault-tolerant neutral-atom architecture for universal quantum computation. \emph{Nature} \textbf{649}, 39--46 (2026). \href{https://doi.org/10.1038/s41586-025-09848-5}{doi:10.1038/s41586-025-09848-5}.
\bibitem{r18} Nakamura, Y., Pashkin, Yu. A. \& Tsai, J. S. Coherent control of macroscopic quantum states in a single-Cooper-pair box. \emph{Nature} \textbf{398}, 786--788 (1999). \href{https://doi.org/10.1038/19718}{doi:10.1038/19718}.
\bibitem{r19} Clarke, J. \& Wilhelm, F. K. Superconducting quantum bits. \emph{Nature} \textbf{453}, 1031--1042 (2008). \href{https://doi.org/10.1038/nature07128}{doi:10.1038/nature07128}.
\bibitem{r20} Arute, F. \emph{et al.} Quantum supremacy using a programmable superconducting processor. \emph{Nature} \textbf{574}, 505--510 (2019). \href{https://doi.org/10.1038/s41586-019-1666-5}{doi:10.1038/s41586-019-1666-5}.
\bibitem{r21} Blais, A., Girvin, S. M. \& Oliver, W. D. Quantum information processing and quantum optics with circuit quantum electrodynamics. \emph{Nat. Phys.} \textbf{16}, 247--256 (2020). \href{https://doi.org/10.1038/s41567-020-0806-z}{doi:10.1038/s41567-020-0806-z}.
\bibitem{r22} Google Quantum AI. Suppressing quantum errors by scaling a surface code logical qubit. \emph{Nature} \textbf{614}, 676--681 (2023). \href{https://doi.org/10.1038/s41586-022-05434-1}{doi:10.1038/s41586-022-05434-1}.
\bibitem{r23} Google Quantum AI and Collaborators. Quantum error correction below the surface code threshold. \emph{Nature} \textbf{638}, 920--926 (2025). \href{https://doi.org/10.1038/s41586-024-08449-y}{doi:10.1038/s41586-024-08449-y}.
\bibitem{r24} Shor, P. W. Scheme for reducing decoherence in quantum computer memory. \emph{Phys. Rev. A} \textbf{52}, R2493--R2496 (1995). \href{https://doi.org/10.1103/PhysRevA.52.R2493}{doi:10.1103/PhysRevA.52.R2493}.
\bibitem{r25} Steane, A. M. Error correcting codes in quantum theory. \emph{Phys. Rev. Lett.} \textbf{77}, 793--797 (1996). \href{https://doi.org/10.1103/PhysRevLett.77.793}{doi:10.1103/PhysRevLett.77.793}.
\bibitem{r26} Fowler, A. G., Mariantoni, M., Martinis, J. M. \& Cleland, A. N. Surface codes: towards practical large-scale quantum computation. \emph{Phys. Rev. A} \textbf{86}, 032324 (2012). \href{https://doi.org/10.1103/PhysRevA.86.032324}{doi:10.1103/PhysRevA.86.032324}.
\bibitem{r27} Bausch, J. \emph{et al.} Learning high-accuracy error decoding for quantum processors. \emph{Nature} \textbf{635}, 834--840 (2024). \href{https://doi.org/10.1038/s41586-024-08148-8}{doi:10.1038/s41586-024-08148-8}.
\bibitem{r28} Peruzzo, A. \emph{et al.} A variational eigenvalue solver on a photonic quantum processor. \emph{Nat. Commun.} \textbf{5}, 4213 (2014). \href{https://doi.org/10.1038/ncomms5213}{doi:10.1038/ncomms5213}.
\bibitem{r29} Farhi, E., Goldstone, J. \& Gutmann, S. A quantum approximate optimization algorithm. Preprint at \href{https://arxiv.org/abs/1411.4028}{arXiv:1411.4028} (2014).
\bibitem{r30} McClean, J. R., Romero, J., Babbush, R. \& Aspuru-Guzik, A. The theory of variational hybrid quantum-classical algorithms. \emph{New J. Phys.} \textbf{18}, 023023 (2016). \href{https://doi.org/10.1088/1367-2630/18/2/023023}{doi:10.1088/1367-2630/18/2/023023}.
\bibitem{r31} Kandala, A. \emph{et al.} Hardware-efficient variational quantum eigensolver for small molecules and quantum magnets. \emph{Nature} \textbf{549}, 242--246 (2017). \href{https://doi.org/10.1038/nature23879}{doi:10.1038/nature23879}.
\bibitem{r32} Harrigan, M. P. \emph{et al.} Quantum approximate optimization of non-planar graph problems on a planar superconducting processor. \emph{Nat. Phys.} \textbf{17}, 332--336 (2021). \href{https://doi.org/10.1038/s41567-020-01105-y}{doi:10.1038/s41567-020-01105-y}.
\bibitem{r33} Ebadi, S. \emph{et al.} Quantum optimization of maximum independent set using Rydberg atom arrays. \emph{Science} \textbf{376}, 1209--1215 (2022). \href{https://doi.org/10.1126/science.abo6587}{doi:10.1126/science.abo6587}.
\bibitem{r34} Cerezo, M. \emph{et al.} Variational quantum algorithms. \emph{Nat. Rev. Phys.} \textbf{3}, 625--644 (2021). \href{https://doi.org/10.1038/s42254-021-00348-9}{doi:10.1038/s42254-021-00348-9}.
\bibitem{r35} Silvério, H. \emph{et al.} Pulser: an open-source package for the design of pulse sequences in programmable neutral-atom arrays. \emph{Quantum} \textbf{6}, 629 (2022). \href{https://doi.org/10.22331/q-2022-01-24-629}{doi:10.22331/q-2022-01-24-629}.
\bibitem{r36} Javadi-Abhari, A. \emph{et al.} Quantum computing with Qiskit. Preprint at \href{https://arxiv.org/abs/2405.08810}{arXiv:2405.08810} (2024).
\bibitem{r37} Wang, H. \emph{et al.} Atomique: a quantum compiler for reconfigurable neutral atom arrays. In \emph{Proceedings of the 51st ACM/IEEE International Symposium on Computer Architecture} 293--309 (IEEE, 2024). \href{https://doi.org/10.1109/ISCA59077.2024.00030}{doi:10.1109/ISCA59077.2024.00030}.
\bibitem{r38} Huang, C. \emph{et al.} ZAP: zoned architecture and performant compiler for field-programmable atom array. \emph{IEEE Trans. Quantum Eng.} \textbf{7}, 3103619 (2026). \href{https://doi.org/10.1109/TQE.2026.3696707}{doi:10.1109/TQE.2026.3696707}.
\bibitem{r39} Lin, W.-H., Tan, D. B. \& Cong, J. Reuse-aware compilation for zoned quantum architectures based on neutral atoms. In \emph{Proceedings of the IEEE International Symposium on High Performance Computer Architecture} 127--142 (IEEE, 2025). \href{https://doi.org/10.1109/HPCA61900.2025.00021}{doi:10.1109/HPCA61900.2025.00021}.
\bibitem{r40} Stade, Y., Lin, W.-H., Cong, J. \& Wille, R. Routing-aware placement for zoned neutral atom-based quantum computing. In \emph{Proceedings of the IEEE/ACM International Conference on Computer-Aided Design} 1--9 (IEEE, 2025). \href{https://doi.org/10.1109/ICCAD66269.2025.11240721}{doi:10.1109/ICCAD66269.2025.11240721}.
\bibitem{r41} Kong, L. \emph{et al.} Compiler framework for directional transport in zoned neutral-atom systems with AOD assistance: a hybrid remote CZ approach. In \emph{Proceedings of the 63rd ACM/IEEE Design Automation Conference} 1--7 (ACM, 2026). \href{https://doi.org/10.1145/3770743.3804196}{doi:10.1145/3770743.3804196}.
\bibitem{r42} Dong, D., Zou, F., Chen, H., Zhu, G. \& Li, Y. Structure-aware compilation for scalable neutral-atom quantum computing. Preprint at \href{https://arxiv.org/abs/2607.01787v1}{arXiv:2607.01787v1} (2026).
\bibitem{r43} Tan, D. B., Lin, W.-H. \& Cong, J. Compilation for dynamically field-programmable qubit arrays with efficient and provably near-optimal scheduling. In \emph{Proceedings of the 30th Asia and South Pacific Design Automation Conference} 921--929 (ACM, 2025). \href{https://doi.org/10.1145/3658617.3697778}{doi:10.1145/3658617.3697778}.
\bibitem{r44} Ruan, J. \emph{et al.} PowerMove: optimizing compilation for neutral atom quantum computers with zoned architecture. In \emph{Proceedings of the 30th ACM International Conference on Architectural Support for Programming Languages and Operating Systems}, Vol. 3, 163--178 (ACM, 2025). \href{https://doi.org/10.1145/3676642.3736128}{doi:10.1145/3676642.3736128}.
\bibitem{r45} Zhang, Z. \emph{et al.} A universal fault-tolerant quantum computing architecture with globally driven atom arrays. Preprint at \href{https://arxiv.org/abs/2611.12098v1}{arXiv:2611.12098v1} (2026).
\bibitem{r46} Huang, C. \emph{et al.} BRIDGE: lazy-move compilation for dual-species neutral-atom quantum computers. Preprint at \href{https://arxiv.org/abs/2606.31833v2}{arXiv:2606.31833v2} (2026).
\bibitem{r47} Huang, H. \emph{et al.} Möbius-guided diagonal-gate compilation with native multiqubit controlled-phase gates on neutral-atom processors. Preprint at \href{https://arxiv.org/abs/2607.08212v2}{arXiv:2607.08212v2} (2026).
\bibitem{r48} Chu, J. \emph{et al.} Scalable algorithm simplification using quantum AND logic. \emph{Nat. Phys.} \textbf{19}, 126--131 (2023). \href{https://doi.org/10.1038/s41567-022-01813-7}{doi:10.1038/s41567-022-01813-7}.
\end{thebibliography}
}
\end{document}